\documentclass[letterpaper,10pt,twocolumn]{article}
\usepackage[margin=0.8in,footskip=0.4in,columnsep=0.26in]{geometry}
\usepackage[T1]{fontenc}
\usepackage{txfonts}
\usepackage{microtype}
\usepackage{graphicx,booktabs,pifont,enumitem,xspace}
\usepackage[table]{xcolor}
\usepackage{caption,listings,titlesec,flushend}
\usepackage[numbers,sort&compress]{natbib}
\usepackage{xurl}
\usepackage[hidelinks,pdfusetitle]{hyperref}

\title{SysWeaver: Mining User-space Utilities for Kernel Fuzzing}
\author{Xinqian Sun, Zijun Hu, Ziyi Guo, Meng Xu, Xinyu Xing}
\date{}
\hypersetup{pdfkeywords={Kernel Fuzzing, Harness Generation}}
\newcommand{\sys}{\textsc{SysWeaver}\xspace}
\newcommand{\sysk}{\textsc{SysWeaver-K}\xspace}
\newcommand{\best}[1]{\cellcolor{black!7}\textbf{#1}}
\newcommand{\fail}{\textit{Fail}}
\newcommand{\na}{\textit{N/A}}
\newcommand{\dash}{\textemdash}
\newcommand{\hit}{\textcolor{green!42!black}{\ding{51}}}
\newcommand{\miss}{\textcolor{red!66!black}{\ding{55}}}

\setlist{itemsep=2pt,topsep=4pt,parsep=0pt,leftmargin=*}
\titleformat{\section}{\large\bfseries}{\thesection}{0.65em}{}
\titleformat{\subsection}{\normalsize\bfseries}{\thesubsection}{0.65em}{}
\titleformat{\subsubsection}[runin]{\normalsize\bfseries}{\thesubsubsection}{0.65em}{}[.]
\titlespacing*{\section}{0pt}{12pt plus 2pt minus 2pt}{5pt}
\titlespacing*{\subsection}{0pt}{9pt plus 2pt minus 2pt}{3pt}
\titlespacing*{\subsubsection}{0pt}{7pt plus 1pt}{0.5em}
\titlespacing*{\paragraph}{0pt}{7pt plus 1pt}{0.5em}
\renewenvironment{abstract}{\small\noindent\textbf{Abstract.}\enspace\ignorespaces}{\par}
\makeatletter
\newcommand{\paperTitle}{\@title}
\makeatother
\begin{document}
\twocolumn[%
\begin{minipage}{\textwidth}
\centering
{\fontsize{19}{22}\selectfont\bfseries \paperTitle\par}
\medskip
{\large Xinqian Sun\textsuperscript{1}\quad Zijun Hu\textsuperscript{1}\quad
Ziyi Guo\textsuperscript{1}\quad Meng Xu\textsuperscript{2}\quad Xinyu Xing\textsuperscript{1}\par}
\smallskip
\textsuperscript{1}Northwestern University, Evanston, Illinois, USA\qquad
\textsuperscript{2}University of Waterloo, Waterloo, Ontario, Canada\par
\smallskip
{\small\ttfamily
xinqian.sun@u.northwestern.edu\quad zijun.hu@northwestern.edu\quad n7l8m4@u.northwestern.edu\par
meng.xu.cs@uwaterloo.ca\quad xinyu.xing@northwestern.edu\par}
\bigskip
\begin{minipage}{0.93\textwidth}
\small
\begin{abstract}
Kernel subsystems are inherently stateful, and
traversing their state machines often requires
well-formed syscall sequences that
satisfy complex temporal and relational constraints.
Although a domain-specific language (DSL) such as Syzlang
can comprehensively describe individual syscalls,
it is limited in expressing meaningful syscall sequences.
In contrast,
a fuzzing harness written in C/C++
can encode such sequences and their subtle constraints,
enabling exploration of deep code paths in a kernel subsystem.
But building such harnesses
requires domain knowledge and manual effort.
Much of the required domain knowledge, however,
already exists in the userspace utilities shipped with a kernel subsystem.
In this paper,
we present \sys,
a subsystem-oriented kernel fuzzer that
automatically synthesizes high-fidelity harnesses by
\emph{weaving} the kernel-interaction logic embedded in userspace utilities with downstream kernel code.
\sys extracts kernel-side manifests
and performs LLM-assisted semantic slicing over userspace utilities
to recover cross-interface workflows and constraints.
It then uses this information to
refine a reachability-first harness skeleton
into mutation-friendly harnesses.
We evaluate \sys on
diverse Linux subsystems and representative out-of-tree modules.
Across targets,
\sys improves code coverage and bug-finding effectiveness
over Syzkaller-based baselines and kernel-only harness generation,
uncovering 11 previously unknown bugs.
\end{abstract}

\end{minipage}\par
\vspace{12pt}
\end{minipage}
]

\section{Introduction}
Linux kernel forms the backbone of modern computing,
and yet
a single defect in the kernel can cause
data corruption, crashes, or full system compromise---%
making kernel correctness and security a challenge.
This challenge is amplified
by Linux’s \emph{monolithic} design and continual evolution:
it comprises many subsystems
(filesystems, networking, device drivers, virtualization, etc.),
each with distinct interfaces and state machines.
Beyond mainline code,
production deployments also rely heavily on
\emph{out-of-tree} kernel modules---vendor drivers,
specialized filesystems, networking, or storage components---further
expanding the attack surface.

Fuzzing~\cite{fuzzingbook} has proven highly effective
at uncovering latent defects by
automatically generating diverse inputs
that explore different program states.
A mainstream line of kernel fuzzing is \emph{template-based} fuzzing, exemplified by Syzkaller~\cite{syzkaller}.
Such fuzzers use a domain-specific language (DSL) to describe
syscall arguments,
resource types, and
basic constraints among the described entities,
which significantly improves mutation efficiency.
Their success, however,
depends on the availability of \emph{high-quality} templates
(e.g., Syzlang~\cite{syzlang} descriptions).
Writing and maintaining these descriptions is
labor-intensive and requires subsystem expertise,
motivating work on
automatically generating or recovering Syzlang specifications
from code or documentation
(e.g., DIFUZE~\cite{difuze}, SyzDescribe~\cite{syzdescribe}, and KSG~\cite{ksg}).

However,
these efforts do not address a more fundamental limitation
of template-based fuzzing:
even with comprehensive descriptions for individual syscalls,
the fuzzer still must \emph{discover the right sequences}.
Template DSLs such as Syzlang
have limited expressiveness for encoding temporal and relational constraints among subsystem-specific syscalls.
As a result,
fuzzers generate syscall sequences largely at random and rely on mutation to stumble upon meaningful ones.
In many subsystems,
deep behaviors are guarded by non-trivial state-machine transitions:
reaching a deep handler may require
a specific \emph{order} of operations,
particular \emph{modes} or \emph{feature flags}, and
correlated \emph{arguments} that are hard to discover through random mutation.
While Syzkaller includes well-defined structures and some explicit dependencies,
template-based mutation still faces a combinatorial explosion of candidate sequences.
Advanced kernel state discovery metrics~\cite{moonshine,sun2021healer,syzgenpp}
help retain more ``meaningful'' sequences during fuzzing,
but still depend on random mutation to uncover them in the first place.

The motivating example in~\autoref{sec:trade-off}
illustrates the complex setup needed to prepare a device driver for relevant ioctl calls, which is nearly impossible to discover by random mutation alone.
Partly for this reason,
Syzbot~\cite{syzbot}---a continuous fuzzing service built on Syzkaller---has run for over 8 years but has covered only 18\% of the kernel source code to date.
More detailed studies report that, within individual subsystems, continuous fuzzing typically reaches only 21\%--46\% branch coverage~\cite{demystifying}.
Similar challenges appear---and are often worse---in out-of-tree modules, which frequently expose custom ioctls or netlink protocols with more complicated arguments and implicit dependencies.

Harness-based fuzzing, in contrast, addresses this ``meaningful sequence'' problem by hard-coding expected syscall sequences and their constraints in a Turing-complete language rather than a DSL
(e.g., a kernel module written in C, as in kAFL~\cite{kafl, nyx}).
An effective harness can reliably drive a kernel subsystem into deep states while still leaving room for exploration through mutable inputs.
The drawback is that building such a harness requires substantial domain expertise:
kernel internals, subsystem protocols, device behaviors, and environment setup.
This burden is even greater for out-of-tree kernel modules.

Recent progress in large language models (LLMs) has enabled automated harness generation for user-space programs
(e.g., OSS-Fuzz-gen~\cite{oss-fuzz-gen}).
However, directly applying these methods to kernel fuzzing faces two obstacles.
First, inferring correct kernel interaction logic often requires reasoning over a very large codebase, which is impractical at kernel scale and incomplete for out-of-tree modules.
Second, without accounting for the stateful nature of kernel subsystems, an LLM-generated harness tends to focus on a single exposed interface
(e.g., an ioctl with one command),
making it closer to a Syzlang description translated into C than to an encoding of a meaningful syscall sequence.

At the same time, there is another underexplored source of information for generating better fuzzing harnesses.
Kernel subsystems---both in-tree and out-of-tree---often ship with \emph{userspace utilities} that already encode the required domain knowledge.
Using distro-packaged DKMS modules~\cite{dkms} as a practical proxy for maintained out-of-tree Linux modules, we estimate that roughly 60\%--70\% of kernel subsystems have userspace utilities when both project-shipped and compatible third-party tools are counted.
These utilities
(e.g., subsystem control tools, configuration daemons, and vendor CLIs)
are written to reliably exercise real functionality and therefore contain:
\begin{enumerate}[topsep=0pt,leftmargin=*]
\item the concrete interfaces used to interact with the subsystem (ioctl commands, syscalls, netlink messages, etc.);
\item the correct invocation order, timing, and combinations of these interfaces; and
\item auxiliary operations, such as arithmetic transformations on arguments and error handling, for robust interaction.
\end{enumerate}

However, many userspace utilities are libraries with no simple path to harness conversion.
Even when a utility is convertible,
\emph{naively} translating it into a harness---for example, lifting an entire CLI code path into a fuzz target---usually produces an oversized, unfocused harness that spends most of its time on option parsing, logging, error handling, and configuration.
Such a harness fails to isolate the essential state transitions needed to reach deep kernel logic.
Our target is the kernel subsystem, not the userspace utility.
What we need instead are \emph{meaningful interaction slices}:
compact sequences of operations corresponding to macro-level functionalities
(e.g., ``start streaming'', ``attach device'', ``create session''),
which can then be synthesized into targeted harnesses that preserve preconditions while exposing flexible, user-controllable arguments for fuzzing.

While the goal is clear, implementing it is challenging:
\begin{enumerate}[topsep=0pt]
    \item \textbf{Kernel-aware userspace slicing.}
    The utility’s high-level functions must be linked to specific kernel entry points and handlers
    (e.g., mapping ioctl numbers or netlink attributes to kernel dispatch logic),
    often across multiple layers of wrappers and headers.
    \item \textbf{Semantic constraint recovery.}
    Valid deep transactions depend on relationships across arguments and return values
    (sizes, indices, handles, negotiated formats),
    which must be preserved while still leaving room for effective mutation.
    \item \textbf{Environment and state setup.}
    Many subsystems, especially out-of-tree ones, require careful initialization
    (device creation, namespace configuration, sysfs knobs)
    before deeper logic becomes reachable, and the harness must recreate these preconditions efficiently and repeatably.
\end{enumerate}

In this paper, we present a hybrid approach, \sys,
that automatically generates kernel fuzzing harnesses by extracting and synthesizing subsystem interaction patterns from vendor-provided userspace utilities.
By unlocking these ``blueprints'' for preconditions and argument semantics,
our method targets deep subsystem logic more effectively than template-based fuzzing while avoiding the expert effort required to manually build harnesses, for both in-tree and out-of-tree modules.
We evaluate \sys across multiple real-world targets and show improved coverage and bug-finding effectiveness, including 11 new bugs discovered, compared with recent efforts on automating kernel fuzzing.

\section{Kernel Fuzzing: Templates vs Harnesses}
\label{sec:background}

Kernel fuzzing has been extensively studied~\cite{kernelfuzzsok} and
existing fuzzers can be broadly categorized
as either template-based or harness-based,
depending on how freely the inputs ---%
syscall sequences and their arguments---can be mutated.

\subsection{Template-based Fuzzing}

Template-based fuzzers, also known as syscall fuzzers~\cite{syzkaller,trinity,ntfuzz64}, are the mainstream in kernel fuzzing.
They rely on DSLs to describe syscall semantics and constraints, guiding mutation and generation during fuzzing.
Syzkaller~\cite{syzkaller} is widely regarded as the state of the art, and its DSL, Syzlang~\cite{syzlang}, is the most comprehensive in practice.
Over the past decade, the community has contributed descriptions for more than 4,000 syscall variants, enabling broad kernel coverage and many bug discoveries.

Their effectiveness, however, depends heavily on template quality.
Accurate syscall specifications still require substantial effort, whether manual~\cite{syzdescribe, difuze, ksg} or LLM-assisted~\cite{kernelgpt,syzgpt}.
More fundamentally, even perfect per-syscall descriptions do not solve the sequence problem:
existing DSLs cannot naturally encode the temporal and relational constraints needed to drive deep, multi-step subsystem workflows.
As a result, Syzkaller still relies on mutation to discover meaningful sequences, while aggressive minimization~\cite{syzmini} can prune long sequences that appear redundant to coverage.
Nuanced multi-call interactions and implicit numeric dependencies therefore remain hard to reach.
Prior techniques for recovering dependencies~\cite{moonshine, sun2021healer, demystifying, syzgenpp} help, but they still assume the fuzzer can generate a useful sequence in the first place.

\subsection{The Meaningful Sequence Trade-off}
\label{sec:trade-off}

An implicit assumption behind template-based syscall fuzzers is
that kernel bugs can arise from
unexpected or unintended interactions among syscalls,
even syscalls across multiple kernel subsystems.
While this is undoubtedly true,
it also suggests that a template-based fuzzer might not be best suited
for uncovering a different style of bugs:
bugs that require depth of execution and precise preconditioning
in the code logic to reach,
which requires a non-trivial sequence of syscalls.
In this paper,
we dub this intentional design choice
as \emph{the meaningful sequence trade-off}.

\begin{figure}[t]
\begin{lstlisting}
// query the unused device index by querying /sys/bus/platform/devices/evdi
// to create a new device node under /dev/dri/card
device_index = find_unused_card_for(NULL, 0);
if (device_index == EVDI_INVALID_DEVICE_INDEX) {
    // write an "1" to the sysfs node to create the device node
    int sys_fd = open("/sys/devices/evdi/add", O_RDWR);
    write(sys_fd, "1", 2);
    device_index = find_unused_card_for(NULL, 0);
}
// device name concatenation
char dev[PATH_MAX] = "";
int fd = 0;
snprintf(dev, PATH_MAX, "/dev/dri/card%d", device_index);
// open the device
fd = open(dev, O_RDWR);
if (fd >= 0) {
    // invoke DRM_IOCTL_DROP_MASTER to yield the display ownership of the fd
    const int err = ioctl(fd, DRM_IOCTL_DROP_MASTER, NULL);
    // error handling paths ...
}
// then the user is able to do other things to the device
// for example, DRM_IOCTL_EVDI_CONNECT
struct drm_evdi_connect cmd = {
    .connected = 1,
    .dev_index = device_index,
    .edid = edid,
    .edid_length = edid_length,
    .pixel_area_limit = pixel_area_limit,
    .pixel_per_second_limit = pixel_per_second_limit,
};
ioctl(fd, DRM_IOCTL_EVDI_CONNECT, &cmd);
\end{lstlisting}
\caption{Initialization sequence of EVDI subsystem. This code is from \texttt{evdi\_lib} and has been simplified for better understanding. }
\label{fig:evdi_seq}
\end{figure}

\textbf{Motivating example.} The Extensible Virtual Display Interface (EVDI)\cite{sub-evdi} is an out-of-tree kernel module that enables virtual display devices for multi-screen management.
Unlike many in-tree drivers that expose a stable, pre-enumerated set of device nodes, EVDI dynamically provisions a new DRM device instance via sysfs.
As shown in Figure \ref{fig:evdi_seq}, to create a new device node under \texttt{/dev/dri/} (e.g.,\texttt{/dev/dri/cardX}), user space must first write to a sysfs control file (e.g., \texttt{/sys/\allowbreak devices/\allowbreak evdi/\allowbreak add}). Only after this step does the corresponding device node appear, enabling further initialization and control through DRM ioctls such as \texttt{DRM\_IOCTL\_\allowbreak EVDI\_CONNECT}.

This workflow embeds two layers of dependency that are difficult to capture in template-driven fuzzing.
First, it couples \emph{distinct interface types} within the same subsystem: the sysfs write is a prerequisite for the ioctl-based control plane. Second, the device node name contains a \emph{dynamic index} (\texttt{cardX}) that must be chosen as an unused identifier.
In practice, user space implements this by enumerating existing DRM devices (e.g., scanning \texttt{/dev/dri/} or querying platform devices under \texttt{/sys/bus/platform/devices/}) to find a vacant index, triggering device creation if necessary, and then constructing the final path \texttt{/dev/dri/cardX} before opening it and issuing ioctls.

Static-analysis-based Syzlang extraction tools can often recover ioctl numbers and associated argument layouts, and they may identify that the subsystem is accessed via a DRM device node.
However, such tools typically focus on ioctl dispatch paths and may miss \emph{non-ioctl} control interfaces such as sysfs files that are essential to making the device node exist in the first place.
Furthermore, the EVDI workflow reuses standard DRM ioctls (e.g., \texttt{DRM\_IOCTL\_DROP\_MASTER}) as part of correct initialization. If the developer ``narrows'' extraction to only the subsystem-specific ioctls, these generic-but-necessary DRM calls can be omitted, breaking the workflow.

Recent efforts such as SyzParam~\cite{syzparam} aim to infer more precise syscall/ioctl parameter constraints and thereby has the capability to discover the \texttt{sysfs} interfaces and produce higher-quality Syzlang specifications. However, even a hypothetically perfect Syzlang specification is not enough to express the auxiliary logic required here.
The dependency is \emph{implicit} and \emph{dynamic}: the correct device index depends on the runtime set of already-provisioned DRM cards, and user space must compute a free \texttt{X} and incorporate it into a file path.
This is not simply an argument constraint on an ioctl; it is an external resource selection procedure intertwined with filesystem enumeration and sysfs side effects.
Consequently, a template-driven fuzzer that relies on static device names and random mutation can fail to reach the subsystem’s meaningful ioctl handlers because it cannot reliably create and open the correct \texttt{/dev/dri/cardX} node.

\subsection{Harness-based Fuzzing}

For kernel fuzzing,
a harness is a small userspace program that
acts as a bridge between the fuzzer and the specific kernel.
The fuzzer mutates a raw data buffer
which will be passed into the harness program
(instead of directly to the kernel via syscalls).
The harness program can execute arbitrary logic
according to the input data in the buffer,
and correspondingly trigger
different kernel operations via syscalls.
Since the harness program maintains full control over how
syscalls are issued,
it can simulate interaction with kernel subsystems
that are somewhat aligned with kernel developers' intentions,
e.g., via
hard-coding flags or commands in syscalls,
prefixing buffers,
enforcing syscall ordering, and
conditioning custom logic based on syscall return values, etc.

Compared with template-based fuzzing,
the degree of freedom in
adding an arbitrary syscall in the syscall sequence or
setting arbitrary values in syscall arguments
is significantly weakened,
in exchange for a more reliable syscall sequence that can
penetrate deep into the code logic of a kernel subsystem and
enable a ``depth-first search'' experience for bugs.
In other words,
the fuzzer does not ``stumble upon'' a meaningful syscall sequence,
instead, it can focus more on exploring code logic along the given path.
As a result,
a kernel fuzzing harness typically targets a single subsystem only and
intentionally forgoes the opportunity to find bugs
that can arise via unexpected combination of syscalls---representing
the other end of \emph{the meaningful sequence trade-off}.

Without a doubt,
the quality of the harness is crucial to the effectiveness
of a harness-based fuzzer.
But
developing a high-quality and comprehensive set of harnesses for a kernel subsystem
can be much harder than enriching Syzlang descriptions for the exposed syscalls.
In fact,
even a small number of syscalls can lead to
an uncountable number of candidate sequences
as possible syscall combinations grow exponentially,
not to mention the domain expertise needed to
understand the subtle interaction and constraints
among their arguments and return values.
So, the key question for us is:
\textbf{how to automatically derive a useful set of harnesses for a kernel subsystem}
leveraging all sources of domain expertise?

\subsection{Our Philosophy on Harness Generation}

We notice that most kernel subsystems
(e.g., device drivers)
not only open-source their code
but also ship with a set of userspace utilities
serving as reference implementation
on how to interact with the subsystem.
This means that the domain knowledge of the subsystem can be found
in two codebases,
the kernel module and userspace utilities.
Correspondingly,
we introduce a two-stage approach in generating the fuzzing harness in \sys:
First,
\sys automatically generates a
lightweight,
coverage-oriented harness that
invokes core entry points of the target subsystem
to establish a baseline of reachable code
using only the kernel code.
Then,
\sys refines this harness using insights extracted from the accompanying userspace utilities--especially the ones that encapsulate expert knowledge of correct usage patterns, argument dependencies, and multi-step workflows.
By analyzing the semantics of these utilities,
\sys mines
parameter initialization sequences,
ioctl ordering, and
inter-subsystem calls that reflect real-world protocols.
Incorporating this extracted knowledge back into our fuzzing harnesses
unlocks deeper paths in the kernel driver,
surfaces complex corner cases, and
captures subtle state-dependent vulnerabilities.
In essence,
we leverage the very utilities developers write for testing, diagnostics, and examples
as a rich source of semantic guidance for our harness generation--unifying
domain knowledge encoded in both the userspace and kernel space.

\section{Design}

\begin{figure*}
    \centering
    \includegraphics[width=\linewidth]{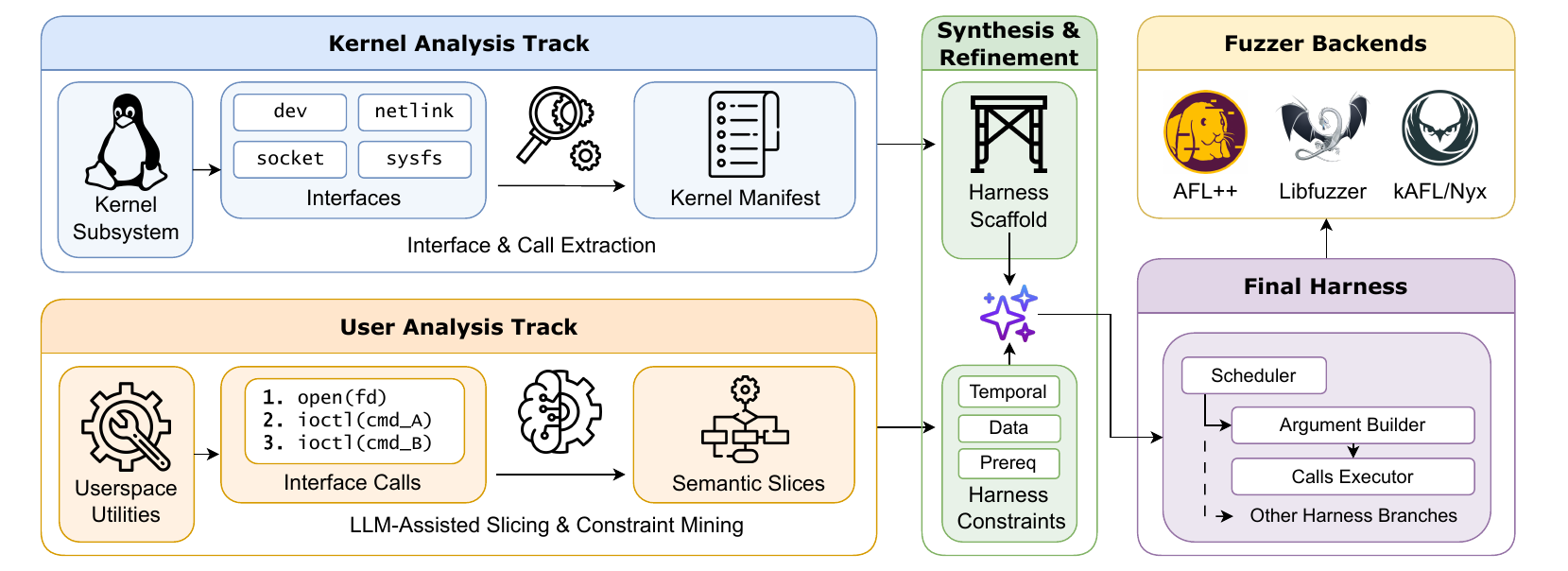}
    \caption{The overall workflow of \sys. }
    \label{fig:workflow}
\end{figure*}

\sys includes an automated pipeline for generating
high-fidelity fuzzing harnesses for Linux kernel subsystems
by cross-referencing kernel interfaces with the expected usage information
mined from their userspace utilities.
\autoref{fig:workflow} shows the overall workflow of \sys.

\sys takes as input
both the kernel subsystem code and
the code of the relevant userspace utility suite.
It harvests the domain knowledge from both sources
with two converging tracks:
the kernel track extracts
interfaces, handlers, constants, and minimal scaffolding from kernel code;
and the userspace track performs LLM-assisted slicing over utilities
to recover
anticipated call sequences,
implicit preconditions,
argument relationships, and
concrete data layouts.
These two tracks join a slice-guided synthesizer that
(1) constructs a reachability-first \emph{skeleton harness}
from the kernel-side manifest and
(2) refines it with subsystem-specific ordering,
builders, and constraints derived from the utility slices.

Intuitively,
the kernel track answers \emph{what} can be reached,
while the utility track answers \emph{how} they should be reached in practice.
This pairing systematizes harness construction
by combining sound enumerations of entry points from kernel code
with pragmatic state-machine knowledge from userspace,
approaching expert-crafted harness fidelity
while maintaining automation and scale.

\textbf{Running example. }
We use the out-of-tree Extensible Virtual Display Interface (EVDI) module to illustrate the design. As shown in Figure \ref{fig:evdi_seq}, EVDI exposes a cross-interface workflow: user space creates a DRM device instance by writing to a sysfs control file (e.g., \texttt{/sys/devices/evdi/add}), discovers an unused \texttt{/dev/dri/cardX} node via enumeration, opens it to obtain an fd, and then drives the device with DRM ioctls such as \texttt{DRM\_IOCTL\_EVDI\_CONNECT}. This mix of sysfs side effects, dynamic device nodes, auxiliary enumeration logic, and ioctl control is precisely the kind of implicit dependency that a reachability-only kernel harness or a purely ioctl-focused specification extractor struggles to capture.

\subsection{Kernel Space Analysis}
\label{sec:kernel-analysis}

The kernel track extracts a \emph{kernel manifest} that
enumerates the exposed entrypoints for the kernel subsystem,
and the information needed to invoke them with well-typed arguments.
The manifest includes:
(1) handler identifiers and type signatures,
(2) source locations and cross-references,
(3) endpoint selectors (e.g., device nodes, sysfs paths, protocol numbers), and
(4) constants and structure definitions used in argument construction.
This manifest enables a baseline harness that
can theoretically exercise most handlers even before utility-guided refinement.

\textbf{Critical struct extraction.}
Given the source code of the subsystem,
\sys locates initialization sites of critical structs
whose fields point to userspace-reachable handlers.
Examples include
\texttt{struct file\_operations} for character devices,
\texttt{struct block\_device\_operations} for block devices, and
protocol-specific \texttt{proto\_ops} tables for networking.
Populated function-pointer fields identify candidate handlers and their interface families.
Subsystems that aggregate multiple interfaces
may expose several such structs, and
\sys enumerates all of them.

\textbf{Symbol and endpoint identification.}
For each populated function pointer field,
\sys records the handler name and type signature,
the path of the source file and cross-references to concrete structs.
These instances are typically referenced by registration routines
that also carry endpoint selectors,
e.g., device node names and major/minor tuples, or, for networking, protocol families, and socket types.
From these references,
\sys builds a bipartite mapping between endpoint selectors and handlers.
This graph seeds input generation and call routing in the synthesizer.

\begin{figure*}
    \centering
    \includegraphics[width=0.86\linewidth]{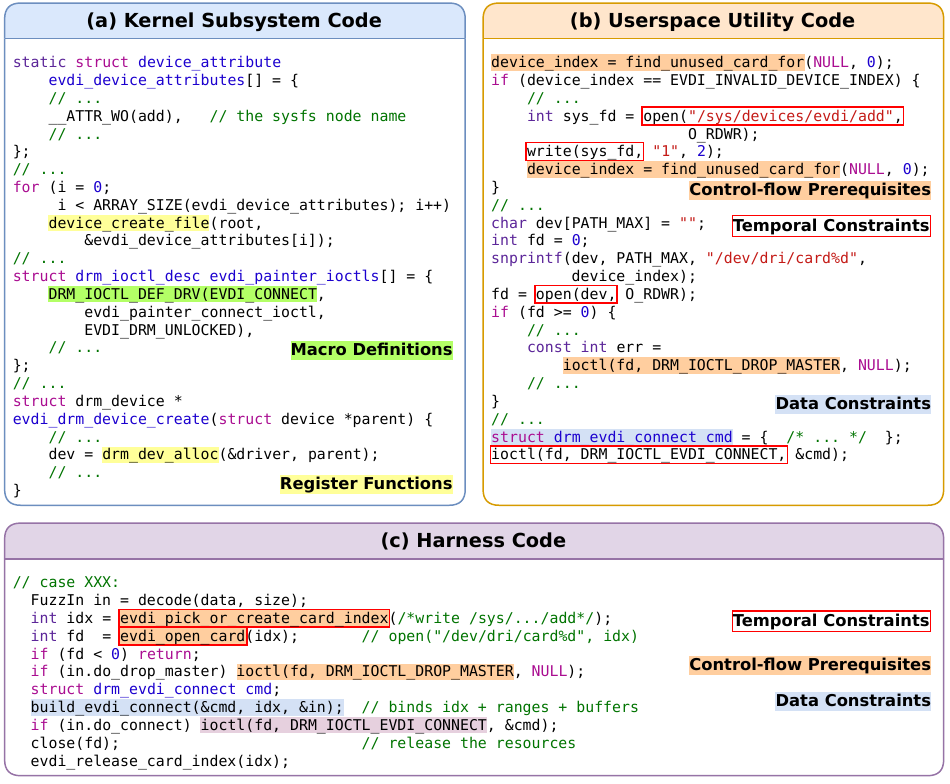}
    \caption{An example of how \sys works with the EVDI subsystem.}
    \label{fig:harness}
\end{figure*}

\textbf{Example.}
For EVDI (see \autoref{fig:harness}(a)),
the manifest needs to capture \emph{both} the sysfs endpoint that creates a device instance and the ioctl entry points that operate on the resulting \texttt{/dev/dri/cardX} fd. Kernel analysis provides the set of relevant ioctl commands and their argument types, and the presence and path of the sysfs control files that gate device creation. This is exactly the structural information needed for reachability, but not sufficient to reconstruct the full cross-interface workflow (which lives in userspace utilities).

\subsection{Userspace Utility Analysis}
Unlike kernel code, userspace utilities are not constrained to fixed patterns,
which prevents mechanical rule-based extraction.
Their input may contain command parsing, configuration, logging, wrappers, and several distinct workflows.
The goal here is to learn \emph{how} subsystem interfaces are invoked in practice.
\sys therefore adopts a slicing-based approach that retains statements relevant to interface calls and their prerequisites, and uses LLM to provide the semantic glue (intent, idioms, implicit contracts) that traditional static analyzers struggle to recover when data crosses the user-kernel boundary.

\subsubsection{Preliminary Analysis}
To scope and index the knowledge surface in the utilities, \sys first performs a lightweight repository inventory analysis. It scans the build system to enumerate binaries and subcommands, providing a map of entry points. \sys then indexes occurrences of interface touchpoints such as \texttt{ioctl()}, \texttt{sendmsg()}, and \texttt{setsockopt()}, and constructs a lightweight call graph to support subsequent slicing. This phase converts the utility codebase into a searchable corpus and enables precise LLM prompts grounded in concrete symbols and files, which will benefit the context division and maintenance in the following steps.

\subsubsection{LLM-assisted Semantic Slicing}
\sys slices the userspace utility to isolate
a minimal set of code logic
needed in order to prepare for the invocation of
an interface exposed by the kernel subsystem.
Given a call to a target interface,
\sys constructs a semantic slice that retains statements necessary to
(1) reach the call along feasible control-flow paths,
(2) satisfy prerequisites (e.g., creating and opening the correct device node), and
(3) construct semantically valid arguments.
The pipeline consists of:

\begin{itemize}[leftmargin=3mm]
\item \textbf{Occurrence localization.} For each target, \sys identifies all invocation sites across the utility codebase.
\item \textbf{Slice centralization.} \sys traces along feasible control flow paths to collect statements that reach the focal call.
\item \textbf{Precondition detection.} Using code semantics, \textsc{Sys\-Weaver} highlights statements that enforce control prerequisites (capability checks, state transitions) or prepare data (buffer allocation, structure field assignment, iterator patterns).
\item \textbf{Noise filtering.} Remove code judged unrelated to the kernel interaction, such as presentation and logging. Error-handling code cannot be treated uniformly as noise: it may contain cleanup or transitions relevant to later operations.
\item \textbf{Slice canonicalization. } Emit a slicing object containing the target call, a path graph, path conditions, value assignments, constants, prerequisites, and an ordered-event recipe.
This normal form improves downstream reasoning about logic
rather than incidental memory layout or hidden effects.
\item \textbf{Slice merging.} Separate per-call slices are merged into normalized workflows with partial orders and admissible variants (e.g., \texttt{open} precedes \texttt{ioctl} sequences), producing slice objects with explicit dependencies. After this step, all the slices based on individual calls will be merged into several slices for the macro-level functionalities in the utility.
\end{itemize}

A path step has an identifier, a source anchor, and a kind such as API call, assignment, resource operation, loop, state guard, or error check.
Edges connect steps and can carry conditions.
A prerequisite records an event, the operation it must precede, supporting step identifiers, and a justification distinguishing observed control flow, data-dependent guards, and heuristic domain knowledge.
Thus, the intermediate artifact is a structured object rather than only a prose summary or pseudo-C excerpt.
After this step, we obtain slices that are both \emph{minimal enough} for robust downstream reasoning and \emph{complete enough} to preserve the end-to-end workflow required to cross from user space into the relevant kernel state.

\textbf{Example.}
The EVDI utility workflow includes auxiliary operations that are essential to reach ioctl handlers: discover an unused card index, instantiate a device via sysfs if needed, build \texttt{/dev/dri/cardX}, open it, perform required DRM setup, and finally issue \texttt{DRM\_IOCTL\_EVDI\_CONNECT}. The code in \autoref{fig:harness}(b) shows the simplified canonicalized slice.

\textbf{Why LLM-assisted semantic slicing is effective for kernel-facing utilities.}
A central challenge in our setting is that
many critical dependencies span across the user-kernel boundary and therefore
do not appear as explicit data flows by examining the userspace code only.
More specifically,
values that matter to kernel behavior are often \emph{encoded} in syscall arguments/return values
rather than passed around in the userspace code directly
(e.g., a device index embedded in \texttt{/dev/dri/cardX}),
\emph{materialized} via side effects (e.g., a sysfs write that causes a device node to appear), or
\emph{mediated} through framework-level plumbing (e.g., generic DRM ioctls and handles).
Therefore,
slicing over the userspace code only tends to
miss necessary auxiliary operations and implicit control prerequisites
occuring in the kernel space,
yielding slices that compile but cannot reach the target handler.
Our pipeline mitigates this problem by combining lightweight static scaffolding
(call-graph localization and path collection) with LLM-based semantic reasoning that
can identify \emph{intent-preserving} dependencies---such as ``this sysfs write enables the subsequent open,'' or ``this enumerated index must match the ioctl field''---even
when the relation is not an explicit def-use chain in userspace code.

\subsubsection{Normalized Subsystem Model}
After extracting a semantic slice for each macro-level utility functionality,
\sys analyzes the slice and
translates it into \emph{subsystem model} that guide harness refinement.
The model makes three kinds of information available to refinement:

\begin{enumerate}
\item \textbf{Operations and prerequisites.} The model records the subsystem operations needed to realize a target functionality, together with the ordering and prerequisite relationships among them. These relationships describe not only which operations should be invoked, but also when an operation becomes valid with respect to previously established subsystem state. For example, in EVDI, \texttt{write(/sys/.../add)} must occur before opening \texttt{/dev/dri/cardX}, and the \texttt{DROP\_MASTER} operation should precede \texttt{EVDI\_CONNECT}.
\item \textbf{Argument semantics.} The model captures the semantic requirements of operation arguments and data structures. It records value domains such as enumerations, bitsets, ranges, and constants, as well as cross-field relationships such as size dependencies. For structure fields, the model specifies C types and initialization strategies, including constant, range-based, and derived values. For example, \texttt{cmd.dev\_index} must match the selected \texttt{cardX} index, \texttt{edid\_length} must match the corresponding buffer size, and pixel dimensions must satisfy subsystem-specific numeric limits.
\item \textbf{Auxiliary operations. } The model also records supporting operations that are outside the target subsystem interface but are required to construct a valid execution context. These operations provide the resources, names, or handles consumed by subsystem calls. Examples include discovering device indices through enumeration, conditionally instantiating devices via sysfs, and constructing paths such as \texttt{/dev/dri/cardX}.
\end{enumerate}

By normalizing these facts into a structured subsystem model, \sys makes call dependencies, resource lifetimes, argument construction rules, and builder obligations explicit. This representation provides a stable interface between semantic slicing, LLM-based reasoning, and downstream harness synthesis.

\subsection{Harness Synthesis and Refinement}
After kernel-side extraction and userspace utility slicing,
\sys synthesizes the final harness
by combining a reachability-first skeleton with slice-guided refinement.
We adopt this two-stage design because it satisfies five harness criteria that are difficult to achieve simultaneously with a single-source approach:

\begin{itemize}[leftmargin=3mm]
\item \textbf{Reachability:} every identified interface is invocable by construction (from kernel manifests).
\item \textbf{Workflow fidelity:} call sequences follow realistic temporal order and prerequisites (from utility slices).
\item \textbf{Constraint expressiveness:}
argument builders encode struct layouts,
relations among fields, and
valid ranges of all the value types.
\item \textbf{Mutation compatibility:} fuzz input is consumed via stable decoding layers that preserve the overall kernel-interaction logic
while allowing controlled variations.

\item \textbf{Extensibility:} adding new subsystems primarily requires new extraction patterns and argument builders, instead of redesigning the entire harness core.
\end{itemize}

\subsubsection{Baseline Harness Generation}
This stage produces a scaffold that selects the correct interface and invokes each handler with minimally well-typed arguments. \sys emits an entry scheduler that demultiplexes raw input bytes into calls, manages resources, and issues interface operations appropriate to the subsystem (e.g., \texttt{ioctl}, \texttt{sendmsg}, \texttt{setsockopt}). Immediate arguments are instantiated from kernel headers and structure definitions; pointer parameters default to generic buffers sized within small valid ranges. Numeric fields receive conservative defaults. Each parameter is annotated with provenance (kernel manifest vs. placeholder) to enable targeted refinement. This strategy ensures theoretical reachability across handlers even before slice-guided specialization.

\subsubsection{Slice-based Harness Refinement}

For each target kernel interface, \sys combines its scaffolded reachability recipe with the workflows recovered from utility slices. Rather than generating an independent final harness for each slice, \sys incrementally refines the target harness using the corresponding subsystem model. Recovered operations and auxiliary actions are incorporated into the scheduler, prerequisite relationships are translated into preparatory calls and guards, and argument semantics are propagated to the corresponding argument builders. For example, enumerated fields can be selected from recovered value sets, bounded integers can be generated within inferred ranges, and derived fields can be constructed from values established earlier in the execution. Procedural setup, such as device discovery and resource acquisition, is retained in the harness and performed in the current execution environment rather than replaced with fixed identifiers.

The refined workflows are then integrated into a single stateful harness. When multiple admissible operation orders exist, \sys may select among them while preserving the prerequisite relationships needed to maintain meaningful subsystem state. At the same time, values and operation choices remain controlled by fuzzer input wherever the recovered relationships permit. The resulting harness therefore follows the inferred workflow closely enough to sustain deeper execution, while retaining enough flexibility to depart from that workflow and exercise invalid states and error-handling paths when unusual inputs are supplied.

Concretely, \sys follows three refinement policies:
\begin{itemize}[leftmargin=3mm]
\item \textbf{Resource-lifetime tracking:} connect resource acquisition, use, and cleanup, and use resources such as file descriptors, buffers, and device indices only while they remain valid.
\item \textbf{Mutation flexibility:} preserve the dependencies required to reach meaningful subsystem states while leaving operation choices and argument values under fuzzer control whenever possible.
\item \textbf{Guarded invalidation:} occasionally relax or violate recovered constraints to exercise invalid inputs and error paths, while avoiding executions that degenerate into repeated early failures.
\end{itemize}

\textbf{Example.}
For EVDI, refinement teaches the harness that the device ioctl \texttt{EVDI\_CONNECT} should not be attempted until a valid \texttt{/dev/dri/cardX} fd exists, and that the \texttt{device\_\allowbreak index} chosen via enumeration must be reused consistently in the ioctl struct. A simplified refined harness is shown in \autoref{fig:harness}(c).
Here, \texttt{evdi\_pick\_\allowbreak or\_create\_\allowbreak card\_index} encodes the cross-interface prerequisite (enumerate $\rightarrow$ sysfs add $\rightarrow$ re-enumerate), while \texttt{build\_evdi\_connect} binds inputs into a structured argument subject to slice-derived constraints. This preserves the fuzzer’s ability to mutate inputs while ensuring the harness can repeatedly reach deep, stateful handlers rather than failing early on missing prerequisites.

\section{Implementation}
We implement \sys as a reactive, tool-augmented graph of LLM agents orchestrated to extract subsystem interfaces, analyze userspace utilities, and synthesize fuzzing harnesses. Each agent exposes a narrow typed interface and invokes external tools such as parsers, filesystem utilities, code search, AST-assisted analysis, and compilers\cite{libclang}. Our prototype consists of 2.7K lines of Python, 2.9K lines of prompt and schema definitions for LLM interactions, and 1.1K lines of C code for the fuzzing runtime and executor.

\sys uses GPT-5\cite{gpt5} as its LLM backbone through structured tool calling and schema-constrained outputs. The orchestrator validates agent outputs, tracks provenance for intermediate evidence, and composes the results into final harnesses through an automated feedback loop. The multi-agent decomposition keeps each analysis stage simple while allowing parallel execution where dependencies permit.

Prompt engineering is also critical to \sys. Each agent uses compact, role-specific chain-of-thoughts\cite{chain-of-thought} prompts with few-shot examples, rather than a single shared prompt for the entire pipeline. We combine this with structured outputs, explicit context selection\cite{contexteng}, and lightweight cognitive tools\cite{cognitivetools} to improve multi-step analysis tasks such as semantic slicing and constraint extraction. This design helps reduce hallucinations\cite{cot} and keeps the agents grounded in the relevant code evidence.

\sys is implemented to remain compatible with multiple fuzzer backends. In our prototype, we provide adaptations for three widely used fuzzers: libFuzzer~\cite{libfuzzer}, AFL++~\cite{afl++}, and kAFL/Nyx~\cite{kafl, nyx}. For each backend, we implement a small support library that initializes the fuzzer runtime, retrieves test cases (e.g., via shared memory), invokes the synthesized fuzzing logic, and collects and reports the coverage.
This design is readily extensible: once a backend-specific support library is available, \sys can run under that fuzzer with minimal additional changes. We further provide a universal shim library that wraps selected standard C library routines to reduce userspace side effects and minimize interference with kernel-space execution during fuzzing, and some fuzzer helper functions to make the generated harness more concise and efficient. Finally, we tailor the guest boot disk image to balance kernel-module availability with execution efficiency.

\section{Evaluation}

We evaluate \sys along four axes:
\begin{enumerate}[leftmargin=3mm]
  \item[-] \textbf{RQ1 (Code Coverage).}
  Does \sys achieve higher kernel-subsystem code coverage
  than state-of-the-art kernel fuzzers?

  \item[-] \textbf{RQ2 (Versatility).}
  Can \sys effectively fuzz out-of-tree kernel modules
  that are traditionally difficult to test
  using template-based approaches such as Syzkaller?

  \item[-] \textbf{RQ3 (Bug Discovery).}
  Can \sys discover distinct, valid, and previously unknown bugs,
  especially those that manifest only along deeper logic paths?

  \item[-] \textbf{RQ4 (Component Analysis).}
  How much does userspace utility analysis---a major source of domain knowledge in \sys---contribute
  to the effectiveness of the generated harnesses?
\end{enumerate}

\subsection{Experimental Setup} \label{sec:setup}

\textbf{Environment.}
We run all the experiments on the same server
equipped with 2$\times$ AMD EPYC 7763 CPUs and 512\,GB RAM,
running Ubuntu 24.04.
We use Linux kernel version 6.8 configured with the syzbot configuration as our target kernel
across all experiments,
and apply only minimal, module-specific adjustments when required
to build or load particular out-of-tree modules.
We use libFuzzer as the fuzzing backend for \sys
due to its widespread availability and minimal integration overhead on mainstream platforms.
We run the target kernel inside QEMU~\cite{qemu},
using a modified Debian 12 root filesystem created via \texttt{debootstrap} as the guest image.
We use the most recent releases of Syzkaller and QEMU available at the start of our experiments.
For each target, we run fuzzing for 24 hours using a single CPU core to control for parallelism effects.
We repeat each experiment multiple times and
report aggregated results to reduce sensitivity to fuzzing randomness.

\textbf{Baselines.}
We compare \sys against \textsc{KernelGPT}, a state-of-the-art LLM-based technique that generates Syzkaller specifications from kernel source code. We select \textsc{KernelGPT} as our primary baseline because it represents the strongest contemporary effort toward automated LLM-assisted kernel fuzzing. Where relevant, we also reference \textsc{SyzDescribe}, an automated Syzkaller specification generator, to contextualize improvements enabled by LLM-based synthesis and to highlight limitations of pre-LLM methods.

\textbf{Benchmarks.}
We curate a diverse set of targets covering both in-tree and out-of-tree code:
(1) \textbf{In-tree subsystems}, based on the dataset used by \textsc{KernelGPT}, spanning representative device-driver and network-socket subsystems; and
(2) \textbf{Out-of-tree modules}, consisting of widely deployed external kernel modules that commonly lack mature Syzkaller templates and are therefore challenging for template-driven fuzzing.

\begin{table*}[tp]
  \small
  \setlength{\tabcolsep}{4pt}
  \renewcommand{\arraystretch}{1.12}
  \centering
  \caption{Code coverage restricted to each in-tree subsystem.
  SW = \sys, SW-K = \sysk, KG = \textsc{KernelGPT}, SD~=~\textsc{SyzDescribe},
  KG\textsuperscript{+} = \textsc{KernelGPT}\textsuperscript{+}.
  \fail{} indicates execution failure and \na{} means not applicable.}
  \label{tab:cov-table}
  \begin{tabular*}{\linewidth}{@{\extracolsep{\fill}} l rrrrr @{\hspace{24pt}} l rrrrr @{}}
    \toprule
    \textbf{Subsystem} & \textbf{SW} & \textbf{SW-K} & \textbf{KG} & \textbf{SD} & \textbf{KG\textsuperscript{+}} &
    \textbf{Subsystem} & \textbf{SW} & \textbf{SW-K} & \textbf{KG} & \textbf{SD} & \textbf{KG\textsuperscript{+}} \\
    \cmidrule(r){1-6}\cmidrule(l){7-12}
    \multicolumn{12}{@{}c@{}}{\textit{Device nodes}} \\
    \addlinespace[1pt]
    btrfs-control & \best{47}   & 28         & 29    & 29          & 29         & qat\_adf\_ctl & 40          & 40          & \fail & \best{45}  & \fail \\
    controlC\#    & \best{582}  & 467        & 172   & \fail       & 280        & rfkill        & \best{106}  & 102         & 22    & 22         & 98    \\
    fuse          & \best{19}   & 15         & 7     & 15          & 11         & rtc\#         & \best{350}  & 344         & 49    & 321        & 59    \\
    hpet          & \best{125}  & 76         & \fail & 81          & \fail      & sg\#          & \best{1087} & 1061        & 247   & \fail      & 540   \\
    i2c-\#        & \best{254}  & 253        & \fail & \fail       & \fail      & snapshot      & \best{20}   & \best{20}   & \fail & \fail      & \fail \\
    kvm           & 3920        & 442        & 50    & \best{5134} & 59         & sr\#          & 532         & 503         & 495   & \best{573} & 559   \\
    loop-control  & \best{1341} & 723        & \fail & 868         & \fail      & timer         & \best{580}  & 314         & 173   & \fail      & 202   \\
    loop\#        & 227         & \best{260} & \fail & 203         & \fail      & udmabuf       & \best{36}   & 32          & \fail & \best{36}  & \fail \\
    mISDNtimer    & \best{62}   & 58         & \fail & 37          & \fail      & uinput        & \best{156}  & 154         & 40    & 126        & 76    \\
    nbd\#         & \best{1725} & 356        & \fail & 356         & \fail      & usbmon\#      & \best{137}  & 121         & \fail & 110        & \fail \\
    nvram         & 128         & 128        & 77    & 62          & \best{147} & vhost-net     & \best{462}  & 424         & 309   & 388        & 344   \\
    ppp           & 137         & 53         & 6     & \best{138}  & 9          & vhost-vsock   & \best{486}  & 437         & 242   & 376        & 260   \\
    ptmx          & \best{1092} & 1085       & 839   & 1002        & 1036       & vmci          & 659         & \best{663}  & \fail & 554        & \fail \\
    \midrule
    \multicolumn{12}{@{}c@{}}{\textit{Socket families}} \\
    \addlinespace[1pt]
    caif\_stream  & \best{92}   & \best{92}  & 74    & \na & \dash & phonet\_dgram & \best{218}  & 197         & 168   & \na & \dash \\
    l2tp\_ip6     & \best{187}  & 119        & 170   & \na & \dash & pppol2tp      & \best{90}   & 62          & 19    & \na & \dash \\
    llc\_ui       & \best{258}  & \best{258} & \fail & \na & \dash & rds           & \best{1278} & 1238        & 924   & \na & \dash \\
    mptcp         & \best{1400} & 1306       & 636   & \na & \dash & rfcomm\_sock  & \best{398}  & \best{398}  & \fail & \na & \dash \\
    packet        & \best{617}  & 601        & 115   & \na & \dash & sco\_sock     & \best{128}  & \best{128}  & \fail & \na & \dash \\
    \bottomrule
  \end{tabular*}
\end{table*}

\subsection{RQ1: Code Coverage}

\textbf{Methodology.}
To quantify the effectiveness of \sys at driving execution into kernel subsystems, we evaluate it on the in-tree benchmark set that contains both character/block device interfaces (device nodes) and network protocol families (sockets). For each target, we measure subsystem coverage using KCOV and report the number of unique coverage points attributed to the corresponding subsystem after 24 hours of fuzzing (\autoref{tab:cov-table}).

\textbf{Baselines and failure handling.}
Both \textsc{KernelGPT} and \textsc{SyzDescribe} extract critical kernel structure information via static analysis of kernel source code. In practice, we found that this design choice leads to frequent failures on real subsystems. \textsc{KernelGPT} sometimes fails to extract the correct handler structure from the source (e.g., identifying an incomplete set of operations), and its LLM-generated descriptions may omit required fields or constraints, producing specifications that either do not compile or explore shallow entrypoints only. \textsc{SyzDescribe}, as a fully rule-based static analysis tool, occasionally derives incorrect device-node paths or other mismatched bindings, which prevents the resulting templates from reaching the intended code.

To ensure a fair comparison, we make a best-effort attempt to repair baseline descriptions when errors are mechanical (e.g., missing includes, trivial type fixes). In addition, both baseline projects provide corrected specifications in their public repositories; when our local reproduction fails but a corrected version is publicly available, we use the public version. However, if the baseline version contains critical semantic issues---for example, it extracts only an \texttt{open} operation without any meaningful request surface, or it targets an incorrect device node path---we mark that target as \emph{Fail} (\autoref{tab:cov-table}), since syscalls derived from these specifications cannot reasonably be expected to even reach the intended subsystem at runtime.

\textbf{Results.}
\autoref{tab:cov-table} shows that \sys achieves strong, consistent coverage across the benchmark set, producing working harnesses for all device-node and socket targets. In contrast, \textsc{KernelGPT} fails on 11/26 device nodes and 3/10 sockets, while \textsc{SyzDescribe} fails on 5/26 device nodes and does not support sockets. Even when restricted to targets where both systems succeed, \sys attains higher subsystem coverage in almost every case. It outperforms \textsc{KernelGPT} on all overlapping device-node targets and all 7 overlapping socket families. Against \textsc{SyzDescribe} on device nodes, \sys achieves higher coverage on most supported targets, though \textsc{SyzDescribe} remains competitive---and occasionally better---on a few cases such as \texttt{kvm} and \texttt{ppp}.

\begin{table*}[tp]
  \small
  \setlength{\tabcolsep}{4pt}
  \renewcommand{\arraystretch}{1.12}
  \centering
  \caption{Target out-of-tree subsystems and their primary userspace interfaces.}
  \label{tab:oot-table}
  \begin{tabular*}{\linewidth}{@{\extracolsep{\fill}} ll @{\hspace{24pt}} ll @{\hspace{24pt}} ll @{}}
    \toprule
    \textbf{Subsystem} & \textbf{Interface} & \textbf{Subsystem} & \textbf{Interface} & \textbf{Subsystem} & \textbf{Interface} \\
    \cmidrule(r){1-2}\cmidrule(lr){3-4}\cmidrule(l){5-6}
    v4l2loopback~\cite{sub-v4l2loopback} & device     & pf-ring~\cite{sub-pf-ring}      & socket        & knem~\cite{sub-knem}                   & device        \\
    aufs~\cite{sub-aufs}                 & filesystem & gtp5g~\cite{sub-gtp5g}          & netlink       & netatop~\cite{sub-netatop}             & procfs        \\
    openzfs~\cite{sub-openzfs}           & filesystem & acpi\_call~\cite{sub-acpi-call} & procfs        & ovpn-dco~\cite{sub-ovpn-dco}           & netlink       \\
    cryptodev~\cite{sub-cryptodev}       & device     & accel-ppp~\cite{sub-accel-ppp}  & netlink       & rapiddisk~\cite{sub-rapiddisk}         & sysfs, device \\
    scst~\cite{sub-scst}                 & device     & evdi~\cite{sub-evdi}            & sysfs, device & ethercat~\cite{sub-ethercat}           & device        \\
    drbd~\cite{sub-drbd}                 & netlink    & jool~\cite{sub-jool}            & netlink       & lttng-modules~\cite{sub-lttng-modules} & procfs        \\
    ksmbd~\cite{sub-ksmbd}               & netlink    &                                 &               &                                        &               \\
    \bottomrule
  \end{tabular*}
\end{table*}

\textbf{Why \sys covers more code.}
Harness-based fuzzing is not inherently superior to template-based fuzzing in coverage, but \sys can compete template-based fuzzing on the subsystems we evaluate because it uses \emph{userspace utilities} as behavioral specifications of real subsystem interactions.
Many subsystems are exercised through multi-step protocols involving file operations, ioctls, socket options, sequencing constraints, and environment assumptions.
By mining utilities, \sys recovers these patterns---including argument shapes, call ordering, and implicit preconditions---and synthesizes harnesses that reproduce realistic workflows rather than isolated calls.
This allows \sys to more reliably reach deep logic and error-handling paths that naive exploration rarely triggers.

By contrast, Syzkaller-based approaches must encode the interface surface in a syscall DSL and then rely on the fuzzer to assemble meaningful sequences.
Even when an auto generated template compiles and includes the relevant ioctls, the search space is still dominated by shallow call patterns, while deeper paths require precise cross-call dependencies---such as returned handles, negotiated parameters, and structured state transitions---that are difficult to express concisely in the DSL and hard to discover from scratch.
Adding a small set of generic syscalls (\textsc{KernelGPT+}) can partially recover missing entry points, but it still does not encode the utility-derived protocols and dependencies that \sys captures automatically.
As a result, \sys continues to outperform \textsc{KernelGPT+} on most targets, underscoring the value of utility-guided harness synthesis for driving execution beyond surface-level handlers.

\subsection{RQ2: Versatility on Out-of-Tree Modules}

\textbf{Goal and methodology.}
RQ2 seeks to answer whether \sys can effectively target out-of-tree (OOT) kernel modules that are traditionally difficult to fuzz using template-based approaches.
We answer this RQ by applying \sys to a diverse set of widely used OOT modules spanning different interface types and integration styles. For each module, we measure \emph{end-to-end compatibility}: whether \sys can (1) analyze the module and its corresponding userspace utilities, (2) synthesize a runnable harness, and (3) execute the module inside our VM-based fuzzing environment with only module-specific build/load adjustments.

\textbf{Results.}
Across the benchmark set, \sys successfully runs on 19 out-of-tree kernel modules (\autoref{tab:oot-table}). Importantly, this process is fully automated from the user's perspective: given the module source and its associated userspace utilities (when available), \sys produces a runnable harness with minimal manual effort beyond standard build and deployment steps. In contrast, template-based baselines such as \textsc{KernelGPT} and \textsc{SyzDescribe} frequently require kernel- or toolchain-specific code modifications to accommodate OOT build systems, nonstandard interface exposure, and module-specific assumptions. Even with such modifications, these baselines still face recurring compatibility issues (e.g., incomplete interface extraction, missing constraints, or mismatched bindings) that prevent reliable fuzzing.

\textbf{Why \sys generalizes to OOT modules and diverse interfaces.}
Two design choices enable \sys to generalize beyond in-tree subsystems and support the diverse interfaces common in OOT modules. First, \sys places the most ambiguity-prone steps---interface discovery, semantic interpretation, and interaction protocol reconstruct-ion---in an LLM-driven analysis loop rather than a brittle rule-based extractor. Second, it limits static analysis to mechanical, error-tolerant tasks such as resolving constants, macros, and struct layouts, and uses these results as candidates that can be cross-checked against the LLM's inferred expectations. This separation is especially important for OOT modules, where build-time variability, heavy macro use, and conditional compilation often defeat rigid pipelines. As a result, \sys can reconcile static artifacts with utility-observed behavior and support not only device nodes and sockets, but also interfaces that prior automated template-generation systems handle poorly, including \texttt{netlink}-based control planes, event channels, and filesystem-facing modules whose attack surface is exposed through mount-related image operations and structured metadata rather than a small set of ioctls.

\textbf{Case studies.}
We highlight two representative OOT modules that illustrate the benefit of utility-guided harnessing for nontraditional interfaces. For \texttt{acpi\_call}, key functionality is exposed through \texttt{procfs} nodes that require writing specific command strings (e.g., via \texttt{echo}) to trigger code paths; \sys learns these formats and sequences from userspace tooling and synthesizes inputs that reach the relevant handlers. Similarly, \texttt{evdi} relies on sysfs-mediated control and configuration operations in addition to standard file operations, and \sys' harness generation captures these workflows without requiring handcrafted templates. Together, these cases demonstrate that \sys can fuzz OOT modules whose primary interaction surface is protocol- and content-driven, rather than syscall-enumeration-driven.

\begin{table*}[tp]
  \centering
  \caption{Bug discovery results. \sysk denotes the variant using only the kernel-space harness skeleton.}
  \label{tab:bug-table}
  \small
  \setlength{\tabcolsep}{3pt}
  \renewcommand{\arraystretch}{1.12}
  \begin{tabular*}{\linewidth}{@{\extracolsep{\fill}}lllcc@{}}
    \toprule
    \textbf{Subsystem} & \textbf{Bug description} & \textbf{Function} & \textsc{SysWeaver} & \textsc{SysWeaver-K} \\
    \midrule
    cryptodev    & null-ptr-deref & \texttt{cryptodev\_cipher\_encrypt}                    & \hit  & \hit  \\
    v4l2loopback & use-after-free & \texttt{v4l2\_loopback\_add}                           & \hit  & \hit  \\
    v4l2loopback & array-index-out-of-bounds & \texttt{v4l2\_loopback\_add}                & \hit  & \miss \\
    drbd         & null-ptr-deref & \texttt{drbd\_get\_connection\_by\_node\_id}              & \hit  & \hit  \\
    aufs         & BUG & \texttt{cpup\_entry}                                              & \hit  & \miss \\
    gtp5g        & divide error & \texttt{find\_urr\_by\_id}                                 & \hit  & \miss \\
    knem         & slab-out-of-bounds & \texttt{knem\_miscdev\_mmap}                        & \hit  & \miss \\
    acpi\_call    & array-index-out-of-bounds & \texttt{acpi\_proc\_write}                   & \hit  & \hit  \\
    evdi         & WARNING & \texttt{sysfs\_remove\_group}                                  & \hit  & \miss \\
    accel-ppp    & BUG & \texttt{\_\_list\_del\_entry\_valid\_or\_report}                        & \hit  & \miss \\
    ethercat     & WARNING & \texttt{\_\_alloc\_pages}                                       & \hit  & \miss \\
    \bottomrule
  \end{tabular*}
\end{table*}

\subsection{RQ3: Bug Discovery}

\textbf{Methodology.}
To evaluate bug-finding capability, we run harnesses generated by \sys against all the subsystems under the same 24-hour, single-core fuzzing budget described in \autoref{sec:setup}. We triage crashes by minimizing inputs, confirming reproducibility, and attributing the fault to a specific kernel/module code location. \autoref{tab:bug-table} summarizes the distinct bugs discovered in our experiments.

\textbf{Results.}
Across all targets, \sys discovered 11 previously unknown (0-day) bugs in different kernel modules (\autoref{tab:bug-table}). These bugs are \emph{distinct} in the sense that they manifest in different subsystems/modules and correspond to different root causes, and \emph{valid} in the sense that each is reproducible with a minimized triggering input and maps to a concrete faulting site.

\begin{figure}[tb]
\begin{lstlisting}
// 1. Prepare required resources.
int udp_fd  = socket(AF_INET,   SOCK_DGRAM, 0);
int rtnl_fd = socket(AF_NETLINK, SOCK_RAW, NETLINK_ROUTE);
int genl_fd = socket(AF_NETLINK, SOCK_RAW, NETLINK_GENERIC);

// 2. Create gtp5g0 with carefully ordered attributes.
req = RTM_NEWLINK("gtp5g0");
add_attr(&req, IFLA_INFO_KIND, "gtp5g");
add_attr(&req, IFLA_GTP5G_FD1, udp_fd);
add_attr(&req, IFLA_GTP5G_PDR_HASHSIZE, 0);   // malformed state
send(rtnl_fd, &req, ...);

// 3. Resolve the created interface, then trigger the vulnerable path.
int family = get_family_id(genl_fd, "gtp5g");
int ifindex = if_nametoindex("gtp5g0");

req = GENL_REQ(family, GTP5G_CMD_DEL_URR);
add_attr(&req, GTP5G_LINK, ifindex);
add_attr(&req, GTP5G_URR_ID, 123);
send(genl_fd, &req, ...);                     // crash
\end{lstlisting}
\caption{The triggering sequence of gtp5g division-by-zero bug. This code has been simplified for better understanding.  }
\label{fig:gtp5g_seq}
\end{figure}

\textbf{Case study: gtp5g kernel module (free5gc).} One representative example is a kernel panic (DoS) in \texttt{gtp5g} caused by a divide-by-zero in \texttt{find\_urr\_by\_id}; the detailed trigger is shown in \autoref{fig:gtp5g_seq}. The bug arises because \texttt{IFLA\_GTP5G\_\allowbreak PDR\_HASHSIZE} is accepted without validation during interface creation, so a crafted \texttt{hashsize=0} later causes a modulo-by-zero in URR lookup logic. Triggering this fault requires a protocol-faithful sequence: creating the \texttt{gtp5g} interface with the malformed configuration and then issuing a generic-netlink \texttt{DEL\_URR} request on that interface.

This case highlights why utility-guided harness synthesis is practically important. In principle, the same bug could also be discovered by manually writing Syzkaller specifications or by using other automated spec-generation methods. However, doing so in practice would require either extensive trial-and-error iterations (and considerable luck) until the fuzzer happens to assemble a semantically valid sequence, or an exceptionally precise hand-crafted template that encodes the full control-plane workflow: all required operations in the correct order, argument structures and allowable ranges, and deterministic dependencies between interfaces (e.g., handles produced by interface creation that must be reused by subsequent generic-netlink commands, which cannot be represented by the built-in ``resource'' dependencies in Syzkaller and must be represented in a hand-crafted intermediate method). Achieving this level of precision demands substantial human labor and near-complete knowledge of the module's protocol and invariants. By contrast, \sys \emph{weaves} the embedded logic in the userspace utilities to the fuzzing harness, allowing it to reconstruct valid interaction protocols and focus fuzzing effort on meaningful variations rather than rediscovering the protocol from scratch.

\subsection{RQ4: Component Analysis}

\textbf{Ablation design.}
To quantify the contribution of userspace utility analysis, we perform an ablation study in which we disable the utility-mining component and generate harnesses using \emph{only} kernel-space information described in \autoref{sec:kernel-analysis}. We refer to this ablated variant as \sysk. Concretely, \sysk keeps the same harness scaffold and coverage collection setup, but restricts synthesis to interfaces and constraints inferred from kernel code alone, without learning interaction protocols, sequencing, or argument formats from userspace utilities.

\textbf{Coverage impact.}
\autoref{tab:cov-table} compares subsystem coverage between \sys and \sysk under the same fuzzing budget. Overall, \sys consistently achieves higher coverage than \sysk across the benchmark suite, indicating that utility-guided protocol reconstruction is a first-order contributor to driving execution beyond shallow entry points. In particular, the largest gaps occur in targets whose effective exercise depends on multi-step workflows (e.g., interface creation/initialization followed by control operations) or on structured content constraints that are difficult to infer robustly from kernel code alone.

\textbf{Bug-finding impact.}
We further compare bug discovery outcomes using the same triage methodology as in RQ3. As summarized in \autoref{tab:bug-table}, \sysk fails to rediscover 7 out of the 11 bugs found by full \sys. These missed bugs predominantly require semantically valid sequences with nontrivial dependencies (e.g., establishing state in one interface and consuming it in another) or depend on module-specific command structures. This result suggests that kernel-only interface extraction is often insufficient for reaching deep, stateful logic: the utility-derived \emph{blueprints} provide the missing protocol knowledge that turns raw interface access into systematically effective exploration.

\textbf{Takeaway.}
Together, the coverage and bug-finding gaps between \sys and \sysk demonstrate that userspace utility analysis is not merely a convenience feature; it materially improves the \emph{effectiveness} of generated harnesses by encoding
realistic interaction protocols and constraints expected by the kernel subsystem
that either the kernel-only synthesis misses or
would require the fuzzer an impractical amount of runtime effort to ``stumble upon''.

\section{Discussion}

\textbf{More Robust Fuzzer Backends for Kernels.}
Our current evaluation uses libFuzzer for its low integration overhead, but \sys is backend-agnostic. Its core output is utility-guided protocol reconstruction, which can be emitted as harnesses for in-process or snapshot fuzzers, syscall specifications for syscall fuzzers, or hybrid workflows (``Syz-'' pseudo calls \cite{syzcalls} in Syzkaller) that combine protocol-aware setup with syscall-level mutation. This flexibility also allows \sys to benefit from existing kernel-fuzzing infrastructure such as crash triage and corpus management.

\textbf{Modules Requiring Specialized Hardware.}
A practical limitation of our evaluation is hardware dependence. Many modules require real devices or high-fidelity emulation to expose meaningful paths, so we focus on targets reachable in our virtualized environment. This is mainly an environmental constraint rather than a limitation of \sys itself: with appropriate hardware access, the same utility-guided analysis can be used to synthesize harnesses for additional device-bound modules.

\textbf{Extending Beyond Linux Kernel.}
Although we focus on Linux kernel subsystems and out-of-tree modules, the core idea of mining protocol knowledge from real utilities should generalize to other low-level, stateful systems. Hypervisors, RTOSes, and embedded kernels also rely on management tools, SDKs, and integration workflows that encode initialization sequences and message formats. Mining these artifacts could similarly enable protocol-faithful harness generation and deeper exploration than static API extraction alone.

\section{Related Works}

Besides the related works discussed in~\autoref{sec:background},
we compare our system with additional works
on kernel fuzzing or harness-based fuzzing.

\textbf{Fuzzing without Syzlang specifications.}
An alternative direction removes the requirement of detailed syscall descriptions altogether.
FuzzNG~\cite{fuzzng} proposes an OS-fuzzing approach that does not rely on intricate syscall grammars/\allowbreak descriptions; instead, it leverages fundamental kernel design features to reshape and simplify the input space, trading specification engineering for different assumptions/configuration and execution support.
This line is complementary to Syzkaller-style approaches as
it improves portability and reduces DSL maintenance.
Moreover, such a fuzzer
might still fall within the scope of \emph{syscall fuzzing}
(i.e., breadth-first search for maximizing code coverage),
we believe its input-reshaping idea could be applicable
to harness-based fuzzing as well,
which might help construct a harness that not only passively feeds input to the kernel,
but also actively waits for kernel's request and adapts dynamically---a future work candidate.

\textbf{Seed and corpus construction for kernel fuzzing.}
Beyond specifications, kernel fuzzing performance is highly sensitive to initial seeds and the ability to preserve cross-call dependencies in the generated programs.
SUNFLOWER~\cite{sunflower} constructs an initial seed corpus by leveraging real-world exploits and proof-of-concept (PoC) programs: it extracts essential syscall sequences from exploits and refines them into valid fuzzing seeds by repairing execution/dependency issues, thereby improving the efficiency of kernel fuzzing in practice.
Compared to specification-centric efforts, these techniques primarily optimize the \emph{starting corpus} and search trajectory rather than the interface model itself.
ECG~\cite{ecg} explores LLM-based corpus generation for embedded operating system fuzzing, using LLMs to produce and mutate high-quality inputs with structured feedback from the fuzzing loop.
While these works are designed for template-based fuzzers, their approaches and insights can be complementary to \sys with proper adaptations and bridgings.

\textbf{LLM-based userspace harness generation.}
Recent work uses LLMs to reduce the human effort of writing fuzz targets and harnesses for user-space libraries~\cite{promefuzz, harnessgenswx, zhang2024effective}.
OSS-Fuzz reports automated fuzz target generation using LLMs (``OSS-Fuzz-gen''\cite{oss-fuzz-gen}), where the system synthesizes harnesses from API context and iteratively repairs them using compiler/runtime feedback to produce buildable fuzz targets at scale.
CKGFuzzer~\cite{ckgfuzzer} explores a complementary design: it integrates a multi-agent pipeline with a code knowledge graph to generate fuzz drivers for API combinations and refine them within the fuzzing loop.
These systems largely target \emph{userspace} APIs and benefit from relatively accessible build environments and clearer function-call boundaries.
To migrate these solutions to kernels, large-scale adjustments will be required to make these solutions know \emph{what can be called} in the kernels.
Even after migration, they primarily learn \emph{how} to call the APIs only from the \emph{fuzzed code} (Linux kernel here), which has limited their capabilities to the level of \sysk.

\section{Conclusion}

We proposed \sys, a subsystem-aware kernel fuzzing system that automatically synthesizes workflow-faithful harnesses for Linux kernel subsystems and out-of-tree modules.
Across a diverse evaluation, \sys improves code coverage and bug finding compared to template-based baselines and kernel-only harness generation, and it uncovered multiple previously unknown bugs.
Based on our current knowledge, \sys is the first tool capable of providing automated fuzzing solution to the out-of-tree kernel modules.
We hope \sys encourages a new research direction in efficient kernel fuzzing and vulnerability discovery by leveraging the rich, but often overlooked, capabilities embedded in the broader software ecosystem--especially existing \emph{userspace} code and utilities outside the kernel itself.

\section{Data Availability}

To support the evaluation of this paper’s contributions and facilitate reproducibility, we provide all artifacts at \url{https://github.com/acdxvfsvd/SysWeaver}. This repository contains the source code of the prototype system, and the dataset used in the evaluation.

\bibliographystyle{unsrtnat}
\bibliography{references}

\end{document}